\documentclass[aps,prb,superscriptaddress,reprint,notitlepage]{revtex4-2}

\usepackage{bm,color}
\usepackage{graphicx}
\usepackage{amsmath, amssymb}
\usepackage{braket}
\usepackage{comment}
\usepackage[compat=1.1.0]{tikz-feynman}
\usepackage{txfonts}

\usepackage[utf8]{inputenc}

\usepackage[hidelinks]{hyperref}

\usepackage{hyperref}
\usepackage{xcolor}
\hypersetup{colorlinks=true}
\usepackage{graphicx}
\usepackage{bm}
\usepackage{amsmath}
\usepackage{amssymb}
\usepackage{xspace}
\usepackage{algorithmic}
\usepackage{algorithm}
\usepackage[capitalise]{cleveref}
\usepackage{txfonts}
\graphicspath{{./figures/}{./}}
\usepackage{physics}
\usepackage{siunitx}
\usepackage{booktabs}
\usepackage{chemformula}
\usepackage{ulem}
\usepackage{orcidlink}
\usepackage{wasysym}

\newcommand{\subfigref}[2]{Fig.~\hyperref[#1]{\ref*{#1}#2}}

\begin{document}
\title{Excitons with collective spin-amplitude dynamics in an itinerant tetrahedral magnet}
\author{Rintaro Eto\orcidlink{0000-0001-8833-1311}}
\email{rintaro.eto@tum.de}
\affiliation{Technical University of Munich, TUM School of Natural Sciences, Physics Department, 85748 Garching, Germany}
\affiliation{Department of Applied Physics, Waseda University, Okubo, Shinjuku-ku, Tokyo 169-8555, Japan}
\author{Rikuo Koitabashi\orcidlink{0009-0007-7235-6590}}
\thanks{These authors (R.K. and H.N.) contributed equally to this work.}
\affiliation{Department of Applied Physics, Waseda University, Okubo, Shinjuku-ku, Tokyo 169-8555, Japan}
\author{Hiroki Nakahara\orcidlink{0009-0006-4273-8304}}
\thanks{These authors  (R.K. and H.N.) contributed equally to this work.}
\affiliation{Department of Applied Physics, Waseda University, Okubo, Shinjuku-ku, Tokyo 169-8555, Japan}
\author{Masahito Mochizuki\orcidlink{0000-0002-0128-0580}}
\email{masa\_mochizuki@waseda.jp}
\affiliation{Department of Applied Physics, Waseda University, Okubo, Shinjuku-ku, Tokyo 169-8555, Japan}
\date{\today} 
\begin{abstract}
    We study spin and charge dynamics of the four-sublattice tetrahedral magnetic state of the single-orbital triangular-lattice Hubbard model at three-quarter filling. Using the random-phase approximation on top of a self-consistent Hartree-Fock solution, we obtain the dynamical spin and charge structure factors from a common spin-charge susceptibility matrix. In addition to low-energy spin waves, the spectra exhibit dispersive excitations with finite-frequency weight in both spin and charge channels, despite the absence of static charge disproportionation. A transformation to sublattice-dependent spin quantization axes reveals that these excitations carry fluctuations of the local magnetic-moment amplitudes, which cannot be described by a linear spin-wave theory of fixed-length moments. We identify these modes as itinerant magnetoexcitons with coupled spin-amplitude and charge-density character, arising without spin-orbit coupling. We further show that a symmetry-allowed spin-orbit coupling gaps out all three Goldstone magnons, while a subset of the magnetoexcitonic modes remains sharp below the particle-hole continuum, free from Landau damping, even near an instability toward incommensurate magnetic order.
    A Zeeman field lifts the degeneracies of the magnetoexcitonic branches, while the tetrahedral symmetry leads to a pseudo-Goldstone mode whose gap is predicted to scale quadratically with the magnetic field.
    Our results highlight the importance of longitudinal spin dynamics in the excitation spectra of itinerant noncoplanar magnets.
\end{abstract}
\maketitle

\section{Introduction}

Collective excitations in magnetic materials are conventionally described in terms of fluctuations of the orientations of ordered magnetic moments. Such a description is highly successful when the amplitude of each moment is rigid. In itinerant magnets, however, the magnetic moments and their fluctuations originate from the same electronic degrees of freedom that carry charge. Consequently, fluctuations of the magnitude of a local moment can participate in collective excitations on an equal footing with transverse spin fluctuations and charge-density fluctuations. Noncollinear magnetic order is particularly interesting in this respect because mutually decoupled spin and charge sectors familiar from certain collinear magnets no longer follow from a global choice of spin quantization axis. Indeed, mixed spin-charge excitations have been predicted in the coplanar helical magnetism of the triangular-lattice Hubbard model~\cite{Cote1995}.

The four-sublattice tetrahedral magnetic state on the triangular lattice is a minimal realization of a noncoplanar triple-$Q$ magnet~\cite{MartinBatista2008,Messio2011}. In this state, the magnetic moments point toward the vertices of a tetrahedron, yielding a finite scalar spin chirality in the absence of a net magnetization. It was shown that a triple-$Q$ state of this kind can emerge in the triangular-lattice Hubbard and Kondo-lattice models at three-quarter band filling as a weak-coupling instability driven by perfect Fermi-surface nesting \cite{MartinBatista2008}. In related Kondo-lattice models, noncoplanar order can also be stabilized away from the perfect nesting condition \cite{AkagiMotome2010,Akagi2012}. The experimental observation of tetrahedral or all-in--all-out-type magnetic order and a large spontaneous Hall response in the intercalated van der Waals compounds CoTa$_3$S$_6$ and CoNb$_3$S$_6$ \cite{Seki2023NPhys,JGPark2023NComm} has established a material motivation for studying this class of magnets.
Although the magnetism of Co-intercalated transition-metal dichalcogenides is often described in terms of localized Co moments coupled to itinerant electrons, recent angle-resolved photoemission studies have revealed Co-derived electronic states near the Fermi level and substantial hybridization between Co~3$d$ and Ta~5$d$ (Nb~4$d$) states~\cite{Popcevic2022,Sas2026}. These observations motivate the exploration of collective excitations beyond the rigid-local-moment description of tetrahedral magnetism. The single-orbital Hubbard model provides a natural minimal framework for investigating the fully itinerant limit, in which magnetism and charge dynamics originate from the same electronic degrees of freedom.

While much attention has been devoted to the electronic transport properties of scalar-chiral magnets~\cite{GWChern2012,Rahmani2013,Seki2023NPhys,JGPark2023NComm,Watanabe2024}, their excitation spectra~\cite{JGParkPRX2025,Drescher2026} require a further distinction between collective rotations and deformations of the ordered moments. A conventional spin-wave theory with one fixed-length moment per sublattice yields four positive-frequency magnon bands in a four-sublattice magnet~\cite{Akagi2013}. It does not contain independent linear fluctuations of the local moment lengths or electronic occupations~\cite{THong2017,Gunnink2025}. These additional degrees of freedom can be important in an itinerant realization of the tetrahedral order. In this context, a central question is whether the fluctuations of local moment amplitudes merely form an incoherent electron-hole continuum, or develop into identifiable collective modes with their own dispersions.

In this work, we investigate the collective excitations of the tetrahedral magnetic state of the triangular-lattice Hubbard model at three-quarter filling using the random-phase approximation (RPA) based on a self-consistent Hartree-Fock (SCHF) solution. By projecting the spin response onto local spin quantization axes, we identify collective excitations beyond conventional transverse spin waves. These additional modes carry both local spin-amplitude and charge-density spectral weight and are referred to here as magnetoexcitons. These modes emerge even in the absence of spin-orbit coupling (SOC), an external magnetic field, and static charge disproportionation. We further show that SOC gaps all three Goldstone branches, while some magnetoexcitons remain below the particle-hole continuum. In contrast, a Zeeman field leaves one symmetry-protected gapless mode and gives rise to a Larmor mode and a pseudo-Goldstone mode with a predicted quadratic field dependence of its gap. The field also induces pronounced splittings of the magnetoexcitonic branches.

\section{Model and methods}
\subsection{Triangular-lattice Hubbard model and mean-field state}

We consider the single-orbital Hubbard model on the two-dimensional triangular lattice,
\begin{align}
    \mathcal H_0={}&-t\sum_{\langle \mathsf r,\mathsf r'\rangle,\sigma}
    \left(\hat c^\dagger_{\mathsf r\sigma}
    \hat c_{\mathsf r'\sigma}+\mathrm{H.c.}\right)
    +U\sum_{\mathsf r}\hat n_{\mathsf r\uparrow}
    \hat n_{\mathsf r\downarrow},
    \label{eq:Hubbard}
\end{align}
where $\hat c_{\mathsf r\sigma}$ annihilates an electron of spin $\sigma$ at site $\mathsf r$, $\hat n_{\mathsf r\sigma} =\hat c^\dagger_{\mathsf r\sigma}\hat c_{\mathsf r\sigma}$, and $\langle\mathsf r,\mathsf r'\rangle$ runs over each nearest-neighbor bond once. The hopping $t>0$ is our energy unit, and $U>0$ is the onsite repulsion. Throughout this work, $n_e=3/4$ denotes a band filling of three quarters, i.e., an average occupation of $2n_e=3/2$ electrons per site.

\begin{figure}[t]
    \centering
    \includegraphics[width=\columnwidth]{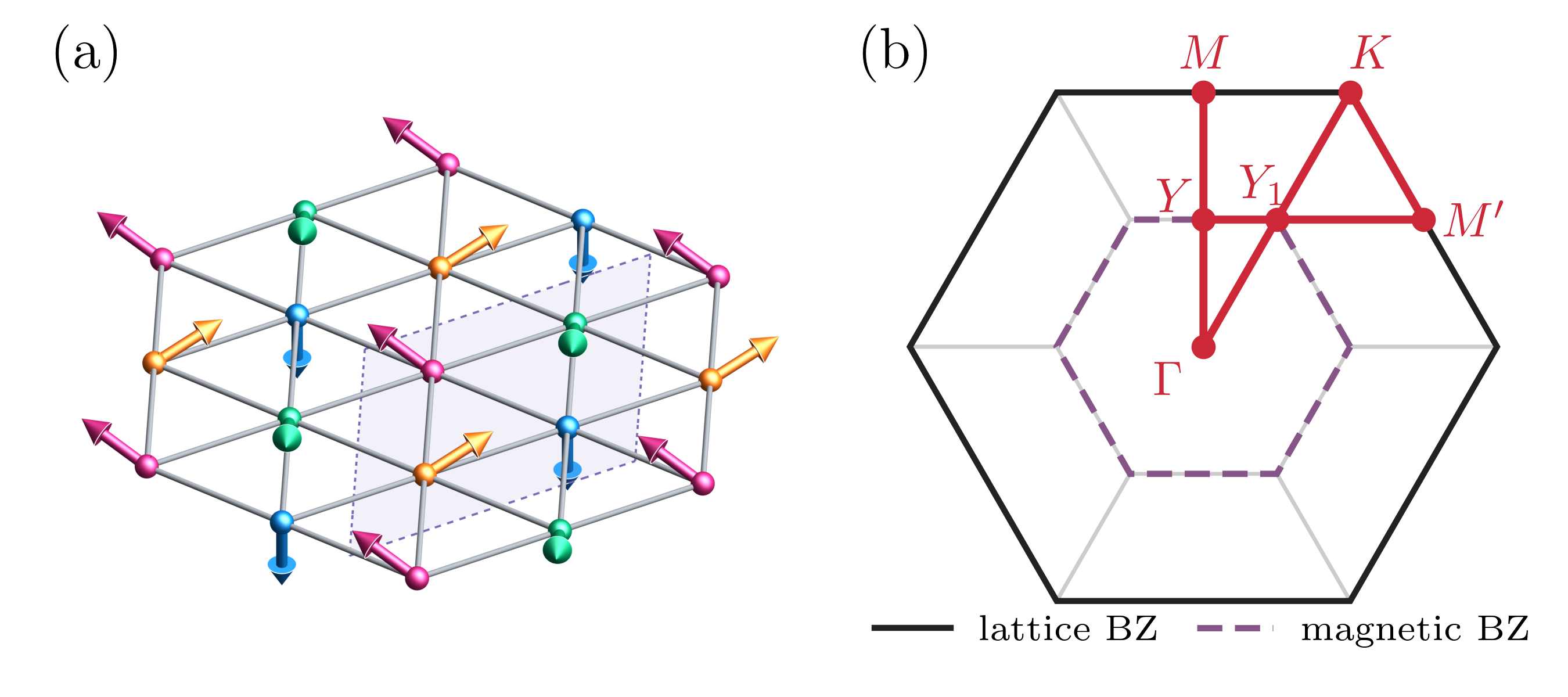}
    \caption{(a) Schematic of the four-sublattice tetrahedral magnetic order on a triangular lattice. The four colors distinguish the magnetic sublattices, and the dashed parallelogram indicates the magnetic unit cell. (b) The lattice Brillouin zone (BZ; black solid hexagon) and the magnetic BZ (purple dashed hexagon), with gray lines indicating the boundaries of neighboring folded zones. The red lines and markers show the momentum path and the high-symmetry points used in the excitation spectra.}
    \label{Fig01}
\end{figure}

We take the nearest-neighbor distance as the unit of length and choose the primitive lattice vectors $\mathbf a_1=(1,0)$ and $\mathbf a_2=(1/2,\sqrt{3}/2)$. We write $\mathsf r=\mathbf R+\mathbf r_a$, where $\mathbf R$ is a Bravais-lattice vector of the four-site magnetic unit cell spanned by $2\mathbf a_1$ and $2\mathbf a_2$, and $a=1,\ldots,4$ labels the four sublattices at $\mathbf r_1=\mathbf 0$, $\mathbf r_2=\mathbf a_1$, $\mathbf r_3=\mathbf a_2$, and $\mathbf r_4=\mathbf a_1+\mathbf a_2$ [Fig.~\ref{Fig01}(a)]. Let $\hat c_{\mathbf R a}$ denote the two-component spinor of annihilation operators, and define the local charge and spin-density operators by
\begin{equation}
    \hat O^\alpha_{\mathbf R a}
    =\hat c^\dagger_{\mathbf R a}\sigma^\alpha
    \hat c_{\mathbf R a}, \qquad \alpha=0,x,y,z,
\end{equation}
with $\sigma^0$ the two-dimensional identity and $\sigma^{x,y,z}$ the Pauli matrices. In this convention, $\hat O^0$ is the density operator and $\hat{\mathbf s}=\hat{\mathbf O}/2$ is the spin operator in units of $\hbar$.

The site-diagonal charge and spin expectation values $n_a=\langle\hat O^0_{\mathbf R a}\rangle$ and $\mathbf m_a=\langle\hat{\mathbf O}_{\mathbf R a}\rangle$ are determined by unrestricted, noncollinear SCHF calculations in the four-site magnetic cell. Up to a constant term, the resulting one-particle Hamiltonian is
\begin{equation}
    \mathcal H_{\rm SCHF}=\mathcal H_t+
    \frac U2\sum_{\mathbf R,a}\hat c^\dagger_{\mathbf R a}
    \left(n_a\sigma^0-\mathbf m_a\cdot\bm\sigma\right)
    \hat c_{\mathbf R a},
    \label{eq:SCHF}
\end{equation}
where $\mathcal H_t$ denotes the hopping part of Eq.~(\ref{eq:Hubbard}). We adjust the chemical potential to maintain the chosen filling. The SCHF Hamiltonian is diagonalized in the magnetic Brillouin zone (MBZ), yielding eight electronic bands $\varepsilon_\nu(\mathbf k)$ and the corresponding Bloch eigenstates $\ket{\mathbf k\nu}$.

In the tetrahedral solution, all four local occupations and moment magnitudes are equal, and the moment directions can be chosen as
\begin{equation}
\begin{aligned}
    \mathbf m_a &\in
    \left\{
        \left( \sqrt{\frac{8}{9}}\cos0,  \sqrt{\frac{8}{9}}\sin0, \frac{1}{3} \right),
        (0,0,-1),
    \right. \\ &\qquad
        \left( \sqrt{\frac{8}{9}}\cos\frac{2\pi}{3},  \sqrt{\frac{8}{9}}\sin\frac{2\pi}{3}, \frac{1}{3} \right), \\
    &\qquad \left.
        \left( \sqrt{\frac{8}{9}}\cos\frac{4\pi}{3},  \sqrt{\frac{8}{9}}\sin\frac{4\pi}{3}, \frac{1}{3} \right)
    \right\}
    \label{eq:tetra}
\end{aligned}
\end{equation}
up to a global spin rotation and the choice of magnetic domain. The state obeys $\sum_a\mathbf m_a=0$, while the scalar spin chirality $\chi_{ijk}=\mathbf m_i\cdot\mathbf m_j\times\mathbf m_k$ on an oriented elementary triangle is nonzero.

Figure~\ref{Fig01}(b) shows the lattice and magnetic Brillouin zones. The reciprocal vectors of the underlying triangular lattice are $\mathbf b_1=2\pi(1,-1/\sqrt{3})$ and $\mathbf b_2=2\pi(0,2/\sqrt{3})$; those of the magnetic lattice are $\mathbf b_1/2$ and $\mathbf b_2/2$. We calculate the spectra along the momentum path $M$--$Y$--$\Gamma$--$Y_1$--$K$--$M'$--$Y_1$--$Y$, where
\begin{equation}
\begin{aligned}
    \Gamma&=(0,0), & Y&=(0,\pi/\sqrt{3}), \\
    Y_1&=(\pi/3,\pi/\sqrt{3}), & M&=(0,2\pi/\sqrt{3}), \\
    K&=(2\pi/3,2\pi/\sqrt{3}), & M'&=(\pi,\pi/\sqrt{3}).
    \label{eq:kpath}
\end{aligned}
\end{equation}
The magnetic reciprocal-lattice vectors connect $\Gamma$ to $M$ and $M'$, while the sublattice form factors give different spectral weights at these equivalent reduced momenta.

\subsection{Dynamical susceptibility in the random-phase approximation}

We calculate the response of both the charge and spin densities by retaining all $16$ local channels $(a,\alpha)$ in the generalized susceptibility. We use the retarded convention
\begin{equation}
    \chi_{ab}^{\alpha\beta}(\mathbf q,z)
    = i\int_0^\infty dt\,e^{izt}
    \left\langle
    [\hat O_a^\alpha(\mathbf q,t),
    \hat O_b^\beta(-\mathbf q,0)]
    \right\rangle ,
    \label{eq:retarded}
\end{equation}
where $z=\omega+i\eta$, $\eta>0$, $\hbar=1$, and the Fourier transform of $\hat O^\alpha_{\mathbf R a}$ is normalized by $1/\sqrt{N_{\rm muc}}$ and taken with the phase $e^{-i\mathbf q\cdot\mathbf R}$. Here $N_{\rm muc}$ denotes the number of magnetic unit cells.

The irreducible susceptibility is evaluated using the self-consistent SCHF eigenstates rather than the noninteracting paramagnetic bands~\cite{Schrieffer1988,Schrieffer1989}. Writing $P_a$ for the projector onto sublattice $a$ and $\Sigma_a^\alpha=P_a\otimes\sigma^\alpha$, we have
\begin{equation}
\begin{aligned}
    [\hat\chi^0(\mathbf q,z)]_{ab}^{\alpha\beta}
    &=-\frac{1}{N_{\rm muc}}
    \sum_{\mathbf k,\nu,\nu'}
    \frac{f_\nu(\mathbf k)-f_{\nu'}(\mathbf k+\mathbf q)}
    {z+\varepsilon_\nu(\mathbf k)-\varepsilon_{\nu'}(\mathbf k+\mathbf q)} \\
    &\quad \times
    \langle\mathbf k\nu|\Sigma_a^\alpha|\mathbf k+\mathbf q,\nu'\rangle
    \langle\mathbf k+\mathbf q,\nu'|\Sigma_b^\beta| \mathbf k\nu\rangle,
    \label{eq:bare}
\end{aligned}
\end{equation}
where $f_\nu(\mathbf k)$ is the Fermi-Dirac distribution and $\mathbf k$ is summed over the MBZ. The RPA susceptibility is given by \cite{Schrieffer1988,Schrieffer1989}
\begin{equation}
    \hat\chi^{\rm RPA}(\mathbf q,z)
    =\left[\hat{1}+\frac U2\hat\chi^0(\mathbf q,z)
    \mathcal V\right]^{-1}\hat\chi^0(\mathbf q,z),
\label{eq:RPA}
\end{equation}
where
\begin{equation}
    \mathcal V_{ab}^{\alpha\beta}
    =(2\delta_{\alpha0}-1)\delta_{\alpha\beta}\delta_{ab}.
\end{equation}

The full matrix inversion allows magnetic and charge density fluctuations to mix without imposing a decoupling of these channels. For an onsite Hubbard interaction the RPA vertex is local; we do not introduce additional nonlocal interaction vertices. Collective modes correspond to poles of Eq.~(\ref{eq:RPA}); an isolated pole below the particle-hole continuum is undamped within this approximation. Spectral features overlapping the continuum, on the other hand, need not correspond to long-lived collective excitations.

The positive-frequency spin and charge spectral functions in the laboratory spin frame are obtained as
\begin{align}
    S(\mathbf q,\omega)={}& \frac{1}{\pi}\mathrm{Im}
    \sum_{ab}\sum_{\alpha=x,y,z}
    e^{-i\mathbf q\cdot(\mathbf r_a-\mathbf r_b)}
    [\hat\chi^{\rm RPA}]_{ab}^{\alpha\alpha},
    \label{eq:S}\\
    N(\mathbf q,\omega)={}& \frac{1}{\pi}\mathrm{Im}
    \sum_{ab}e^{-i\mathbf q\cdot(\mathbf r_a-\mathbf r_b)}
    [\hat\chi^{\rm RPA}]_{ab}^{00},
    \label{eq:N}
\end{align}
where the argument $(\mathbf q,\omega+i\eta)$ of $\hat\chi^{\rm RPA}$ is implicit. The sublattice form factors unfold the spectral weight from the MBZ to the momentum transfer of the corresponding probe. In Eqs.~(\ref{eq:S}) and (\ref{eq:N}), we use the Pauli-density spin normalization; the correlator of $\hat{\mathbf s}$ carries an additional factor of $1/4$. These expressions give the inelastic dynamical structure factors at zero temperature, with the conventional detailed-balance factor required at nonzero temperature.

\subsection{Local transverse and longitudinal projections}

In the noncoplanar state, the local transverse directions differ from one sublattice to another. Accordingly, the laboratory-frame spin structure factor does not by itself distinguish the motion of moment orientations from that of moment amplitudes. To make this distinction, we introduce a static, sublattice-dependent rotating spin frame in which the local $z$ axis is aligned with $\mathbf m_a=(\sin\theta_a\cos\phi_a,\sin\theta_a\sin\phi_a, \cos\theta_a)$.
The corresponding local spinor basis is
\begin{align}
    \ket{+}_a={}&\cos(\theta_a/2)\ket{\uparrow}
    +e^{i\phi_a}\sin(\theta_a/2)\ket{\downarrow},\nonumber\\
    \ket{-}_a={}&-e^{-i\phi_a}\sin(\theta_a/2)\ket{\uparrow}
    +\cos(\theta_a/2)\ket{\downarrow}.
    \label{eq:bases_sublattice_dependent}
\end{align}
Let $W_a=(\ket{+}_a,\ket{-}_a)$ be the unitary transformation whose columns are these spinors. In terms of $\tilde c_{\mathbf R a}=W_a^\dagger\hat c_{\mathbf R a}$, the rotated density operators are
\begin{align}
    \tilde O_{\mathbf R a}^{\mu}
    &=
    \tilde c_{\mathbf R a}^\dagger\sigma^\mu
    \tilde c_{\mathbf R a}
    =\sum_\alpha D_a^{\mu\alpha}\hat O_{\mathbf R a}^\alpha,\\
    D_a^{\mu\alpha}&=\frac12\mathrm{Tr}
    [\sigma^\alpha W_a\sigma^\mu W_a^\dagger].
    \label{eq:rotation}
\end{align}
In particular, $\tilde O^z_{\mathbf R a} =\mathbf m_a\cdot\hat{\mathbf O}_{\mathbf R a}$ and $\tilde O^0_{\mathbf R a}=\hat O^0_{\mathbf R a}$. The susceptibility in the local frame is a projection of the same RPA matrix,
\begin{equation}
    [\tilde\chi]_{ab}^{\mu\nu}
    =\sum_{\alpha\beta}D_a^{\mu\alpha}
    [\hat\chi^{\rm RPA}]_{ab}^{\alpha\beta}D_b^{\nu\beta}.
    \label{eq:rotatedchi}
\end{equation}
We define
\begin{align}
    \tilde S_\perp(\mathbf q,\omega)
    &= \frac1\pi\mathrm{Im}\sum_{ab}\sum_{\mu=x,y}
    e^{-i\mathbf q\cdot(\mathbf r_a-\mathbf r_b)}
    [\tilde\chi]_{ab}^{\mu\mu},\\
    \tilde S_\parallel(\mathbf q,\omega)
    &= \frac1\pi\mathrm{Im}\sum_{ab}
    e^{-i\mathbf q\cdot(\mathbf r_a-\mathbf r_b)}
    [\tilde\chi]_{ab}^{zz}.
    \label{eq:Slong}
\end{align}
The longitudinal operator is independent of the choice of azimuthal axes in the plane normal to each equilibrium moment. The transverse structure factor is defined with the particular local-frame choice of Eq.~(\ref{eq:bases_sublattice_dependent}). Because the transformations are sublattice dependent, the sum of the two rotated spectra is not in general equal to the laboratory-frame spectrum at the same momentum. The transformation does not change collective-mode frequencies, but rather their projected spectral weights.

The local density and longitudinal spin operators can alternatively be written as
\begin{equation}
    \tilde O_a^0 = \hat n_{a+}+\hat n_{a-}, \quad
    \tilde O_a^z = \hat n_{a+}-\hat n_{a-},
\label{eq:densitydifference}
\end{equation}
where $\hat n_{a\pm}=\tilde c^\dagger_{a\pm}\tilde c_{a\pm}$ (the cell index is suppressed). Thus the local spin-amplitude and charge-density fluctuations both probe fluctuations of the occupations in the locally spin-polarized electronic basis. In a rigid-moment linear spin-wave theory only the transverse operators have terms linear in the spin-wave amplitudes. The local longitudinal response therefore provides a direct diagnostic for the additional linear electronic degrees of freedom retained by SCHF+RPA.

\section{Results}
\subsection{Spin and charge excitation spectra}

\begin{figure*}[t]
    \centering
    \includegraphics[width=0.96\textwidth]{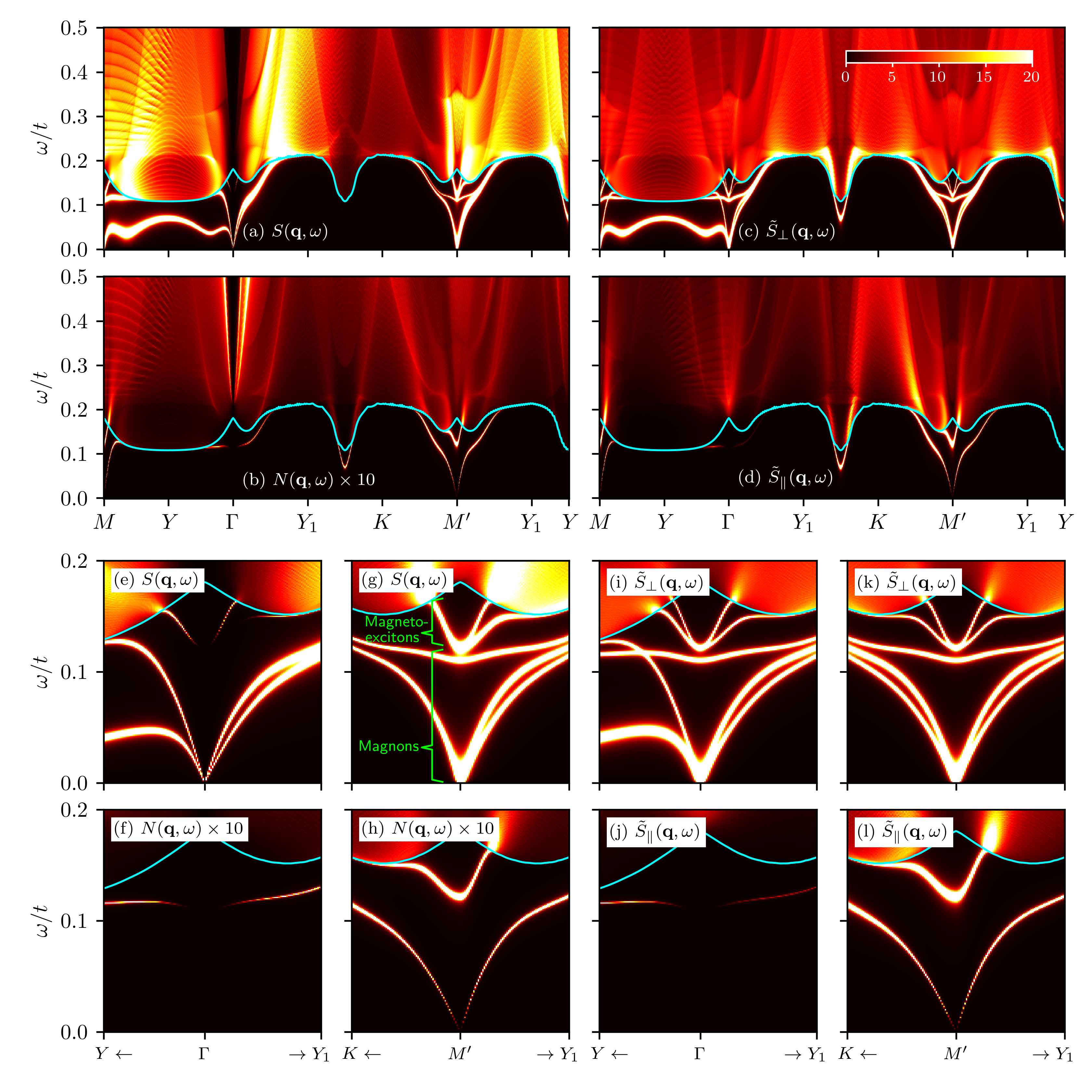}
    \caption{Spin and charge excitation spectra of the tetrahedral magnetic state at $n_e=3/4$ and $U/t=2.5$ in the absence of SOC. (a) Laboratory-frame spin structure factor $S(\mathbf q,\omega)$, (b) charge structure factor $N(\mathbf q,\omega)$, (c) local transverse spin structure factor $\tilde S_\perp(\mathbf q,\omega)$, and (d) local longitudinal spin structure factor $\tilde S_\parallel(\mathbf q,\omega)$ along the momentum path in Fig.~\ref{Fig01}(b). Panels (e)--(l) resolve the low-energy spectra in restricted momentum windows around $\Gamma$ and $M'$: (e),(g) $S$; (f),(h) $N$; (i),(k) $\tilde S_\perp$; and (j),(l) $\tilde S_\parallel$. The green brackets in (g) distinguish the four magnon branches from the additional magnetoexcitonic branches in this momentum window. The arrows on the horizontal axes of the enlarged panels indicate the directions toward the indicated high-symmetry points rather than the endpoints of the full path. The color scale is common to all panels; the charge spectra in (b), (f), and (h) are multiplied by ten for visibility. Cyan lines indicate the lower threshold of the particle-hole continuum.}
    \label{Fig02}
\end{figure*}

Figure~\ref{Fig02} shows the spin and charge excitation spectra of the tetrahedrally ordered state at $U/t=2.5$ in the absence of SOC and an external magnetic field. At this interaction strength, the SCHF electronic structure is insulating, with a finite gap between the occupied and unoccupied quasiparticle bands. The electronic gap provides a finite energy window below the particle-hole continuum in which undamped collective excitations can exist within the RPA. We first examine the laboratory-frame spectra in Fig.~\ref{Fig02}(a),(b) and their low-energy enlarged views in Fig.~\ref{Fig02}(e)--(h). Owing to the complete spontaneous breakdown of global spin-rotation symmetry and the absence of a net magnetization, the tetrahedral state hosts three linearly dispersing Goldstone modes at the center of the MBZ. The same three eigenfrequencies recur at $\Gamma$, $M$, and $M'$, which are equivalent modulo magnetic reciprocal-lattice vectors, although their spectral weights differ owing to the sublattice form factors.

Near $\Gamma$ [Fig.~\ref{Fig02}(e)], the two lower-energy Goldstone branches are degenerate along the direction toward $Y$ ($\Gamma$--$M$), whereas the two higher-energy branches are degenerate along the direction toward $Y_1$ ($\Gamma$--$K$). This direction-dependent degeneracy was also reported in Ref.~\cite{CostaFernandezRossier2026}. Around $M'$ [Fig.~\ref{Fig02}(g)], both segments of the enlarged momentum path fold onto symmetry-related $\Gamma$--$K$-type directions, exhibiting a lower nondegenerate branch and an upper doubly degenerate branch with different spectral weights in the unfolded response.

The number of conventional magnon branches is fixed by the number of magnetic sublattices: since each of the four fixed-length moments supplies one canonical pair of transverse spin-wave variables, there are exactly four positive-frequency magnon branches in linear spin-wave theory~\cite{Akagi2013}. The three Goldstone branches are therefore accompanied by a single gapped (optical) magnon branch. In the enlarged momentum window around $M'$ [Fig.~\ref{Fig02}(g)], this fourth branch appears as the nearly flat, lowest gapped mode with an energy of approximately $\omega/t=0.11$ at $M'$. Its counterpart around $\Gamma$ is particularly apparent in the local transverse spectrum [Fig.~\ref{Fig02}(i)], with a strongly suppressed laboratory-frame spectral weight near $\Gamma$. These four branches constitute the magnon sector indicated by the lower green bracket in Fig.~\ref{Fig02}(g).

Remarkably, several additional dispersive branches are observed above the optical magnon branch in the same momentum window, as indicated by the upper green bracket in Fig.~\ref{Fig02}(g). The lowest of these excitations is triply degenerate at the center of the MBZ, represented by $M'$ in the unfolded spectrum of Fig.~\ref{Fig02}(g), with an excitation energy of $\omega/t\simeq0.12$. This threefold degeneracy originates from the symmetry of the tetrahedral magnetic state. At the center of the MBZ, primitive lattice translations combined with $\pi$ spin rotations define four symmetry sectors, three of which are related by a combined threefold rotation of the lattice and spins. Excitations belonging to these three sectors are therefore degenerate at the center of the MBZ. Away from this momentum, the threefold degeneracy is lifted, and multiple dispersive branches are resolved below the particle-hole continuum. The existence of these additional collective modes is beyond the description of linear spin-wave theory with four fixed-length magnetic moments per magnetic unit cell, which accommodates only four one-magnon bands.

The charge structure factor provides further information on the microscopic character of these additional excitations. In Fig.~\ref{Fig02}(h), the additional gapped branch above the optical magnon exhibits a pronounced charge response, whereas the charge spectral weight of the nearly flat optical magnon is strongly suppressed around $M'$. The full momentum spectrum [Fig.~\ref{Fig02}(b)] also shows a sharp, strongly dispersing charge-carrying feature with a minimum at $\omega/t\simeq0.07$ between $Y_1$ and $K$. In contrast, the charge response near $\Gamma$ is weak in the low-energy window [Fig.~\ref{Fig02}(f)]. At exactly $\Gamma$, conservation of the total electron number and total spin in the absence of SOC and an external magnetic field requires $N(\mathbf{0},\omega)=S(\mathbf{0},\omega)=0$ for $\omega>0$. These constraints do not require the corresponding spectral weights at $M'$ to vanish, despite its equivalence to $\Gamma$ modulo a magnetic reciprocal-lattice vector. The presence of charge spectral weight alone is not sufficient to distinguish the magnetoexcitons from magnons: even the Goldstone-derived branches can acquire a finite charge response away from their gapless points, as observed around $M'$. In the following, we use the local-frame spin response in addition to the counting of magnon branches to establish the physical character of the additional modes.

\subsection{Longitudinal spin fluctuations and magnetoexcitons}

We now examine the spectra projected onto the local transverse and longitudinal spin channels, $\tilde S_\perp(\mathbf q,\omega)$ and $\tilde S_\parallel(\mathbf q,\omega)$, shown in Fig.~\ref{Fig02}(c),(d), respectively. The three acoustic magnon branches carry predominantly transverse spectral weight [Fig.~\ref{Fig02}(i),(k)], whereas their longitudinal weight is strongly suppressed on approaching the Goldstone momenta. This property follows directly from the nature of the Goldstone modes as infinitesimal rotations of the ordered spin texture. For a common infinitesimal rotation $\delta\bm\vartheta$, the local magnetic moments vary according to
\begin{equation}
    \delta\mathbf m_a=\delta\bm\vartheta\times\mathbf m_a,
    \qquad
    \mathbf m_a\cdot\delta\mathbf m_a=0.
    \label{eq:rotationmode}
\end{equation}
A rigid rotation therefore changes neither the local moment lengths nor the onsite charge densities. At nonzero reduced momentum, deviations from a rigid rotation can generate both longitudinal and charge weight in these magnon branches, particularly around $M'$ [Fig.~\ref{Fig02}(h),(l)].

The nearly flat gapped branch at $\omega/t\simeq0.11$ is prominent in the transverse spectra in both enlarged momentum windows, consistent with its identification as the fourth magnon branch. At $M'$, the charge-density and local longitudinal spin-density operators belong to the same nontrivial symmetry sector of the combined lattice translations and spin rotations discussed above. Consequently, both operators have vanishing matrix elements for the nondegenerate optical magnon at $M'$, whereas they probe the same member of the triply degenerate excitation above it. The substantial spectral weights of this excitation in both the charge and local longitudinal spin channels [Fig.~\ref{Fig02}(h),(l)] therefore establish its coupled spin-amplitude and charge-density character. 
We identify these collective modes beyond the four conventional magnon branches as itinerant magnetoexcitons. Their formation requires neither SOC nor static charge disproportionation. For the isolated branches below the particle-hole continuum, Landau damping is absent within the SCHF+RPA description.

We emphasize that the local-frame projection is not a classification by a conserved global spin quantum number. The transverse spectrum contains the four magnons but can also contain spectral weight from the magnetoexcitons, as seen in Fig.~\ref{Fig02}(k); conversely, the magnon dispersions can acquire longitudinal weight at finite wave vector. The distinction between the two types of excitations thus relies on the number of branches and the character of their spectral weights, rather than on a strict decoupling of transverse and longitudinal response channels.

\subsection{Effect of spin-orbit coupling}

We next investigate the effects of SOC on the magnon and magnetoexciton spectra identified above. Motivated by the chiral noncentrosymmetric crystal structure with the space group $P6_322$ (No.~182) of the Co-intercalated triangular-lattice magnets CoTa$_3$S$_6$ and CoNb$_3$S$_6$~\cite{Seki2023NPhys,JGPark2023NComm}, we introduce the following symmetry-allowed nearest-neighbor antisymmetric SOC,
\begin{align}
    \mathcal H_{\rm SOC}={}&-i\lambda
    \sum_{\langle\mathsf r,\mathsf r'\rangle}
    \hat c^\dagger_{\mathsf r}
    \left(\hat{\mathbf d}_{\mathsf r\mathsf r'}\cdot\bm\sigma\right)
    \hat c_{\mathsf r'}+\mathrm{H.c.},
    \label{eq:SOC}
\end{align}
where $\hat{\mathbf d}_{\mathsf r\mathsf r'}=(\mathsf r-\mathsf r')/|\mathsf r-\mathsf r'|$ is the unit vector along the nearest-neighbor bond and $\lambda$ denotes the strength of SOC. Unlike the Rashba-type SOC, the spin-orbit field associated with this term is parallel to the bond direction. Such a bond-parallel SOC is compatible with the chiral crystallographic symmetry of the above compounds, whose space group contains only proper rotations and translations.

The introduction of SOC generates an effective uniaxial magnetic anisotropy with the principal axis perpendicular to the triangular-lattice plane and lifts the continuous degeneracy with respect to the global orientation of the tetrahedral spin configuration. Our SCHF calculations further reveal that the tetrahedral magnetic state acquires a finite net magnetization perpendicular to the lattice plane, i.e., $\sum_a\mathbf m_a\parallel\hat{\mathbf z}$, upon introducing SOC, which is consistent with the experiments~\cite{Seki2023NPhys}. The magnetic compensation of the tetrahedral state in the nonrelativistic limit is thus lifted, giving rise to weak ferromagnetism. Nevertheless, since the SOC term in Eq.~(\ref{eq:SOC}) preserves time-reversal symmetry, the two magnetic domains characterized by opposite scalar spin chiralities and opposite net magnetizations remain energetically degenerate in the absence of an external magnetic field.

\begin{figure*}[t]
    \centering
    \includegraphics[width=\textwidth]{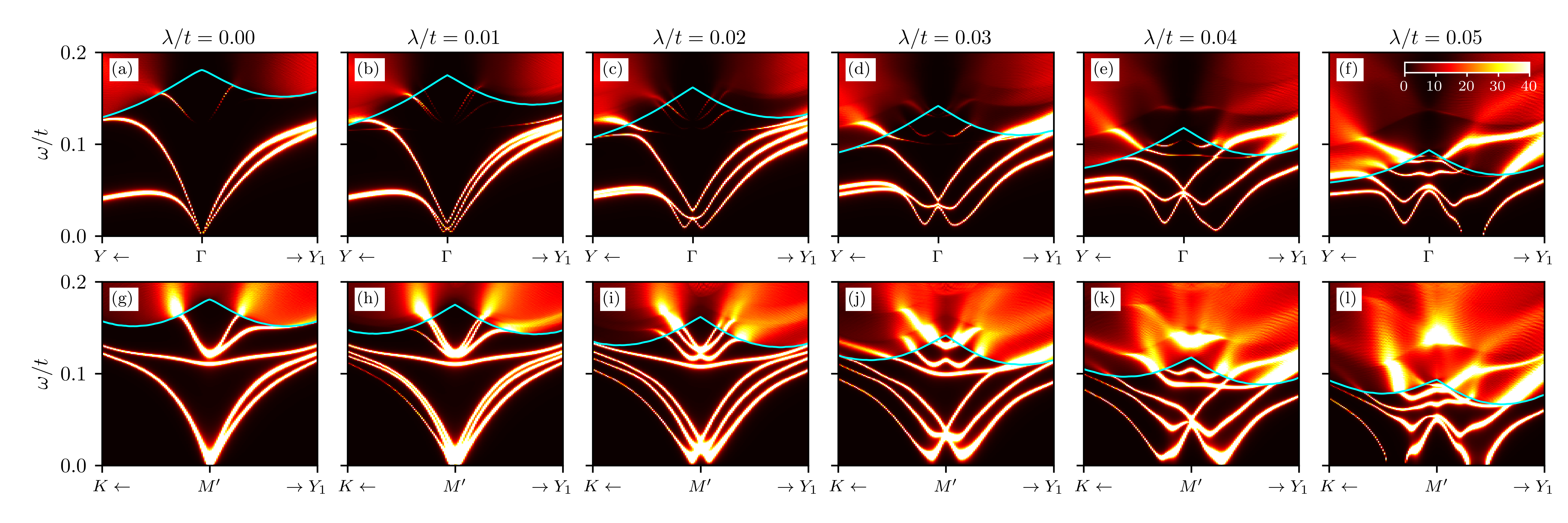}
    \caption{Evolution of the laboratory-frame spin structure factor $S(\mathbf q,\omega)$ with SOC at $n_e=3/4$ and $U/t=2.5$. Successive columns correspond to $\lambda/t=0$, $0.01$, $0.02$, $0.03$, $0.04$, and $0.05$. The upper row [(a)--(f)] resolves the excitation spectra near $\Gamma$ along the directions toward $Y$ and $Y_1$, whereas the lower row [(g)--(l)] resolves those near $M'$ along the directions toward $K$ and $Y_1$. All panels use a common intensity scale.
    Cyan lines indicate the lower threshold of the particle-hole continuum.}
    \label{Fig03}
\end{figure*}

Figure~\ref{Fig03} shows the evolution of the dynamical spin structure factor upon increasing $\lambda/t$ from zero to $0.05$ at $U/t=2.5$. The most striking effect of SOC on the magnon spectra is the opening of excitation gaps in all three Goldstone branches at $\Gamma$ and $M'$. Although SOC generates an effective uniaxial magnetic anisotropy, the microscopic spin-dependent hopping in Eq.~(\ref{eq:SOC}) is not invariant under continuous global spin rotations even about the axis perpendicular to the lattice plane. Consequently, none of the three Goldstone modes of the nonrelativistic tetrahedral state remains protected at finite SOC. In addition to the opening of the excitation gaps, SOC lifts some of the degeneracies of the magnon branches along the high-symmetry directions. These splittings become particularly discernible at $\lambda/t=0.02$ [Fig.~\ref{Fig03}(c),(i)], where three distinct low-energy gapped branches can be resolved.

In contrast to the Goldstone magnons, the magnetoexcitons are already gapped in the nonrelativistic limit, and their existence is not tied to continuous spin-rotation symmetry. SOC lifts the threefold degeneracy of the magnetoexcitonic modes at the center of the MBZ. A direct evaluation of the RPA poles reveals three nondegenerate modes: one shifts toward lower energies relative to the zero-SOC excitation energy, whereas the other two shift toward higher energies and remain relatively close to each other. The splitting between the two higher-energy modes is therefore less clearly resolved in the spin structure factor [Fig.~\ref{Fig03}(h)--(j)]. Despite these SOC-induced modifications of the magnetoexcitonic spectra, some branches remain separated from the particle-hole continuum and thus free from Landau damping within the SCHF+RPA framework, as seen around $M'$ in Fig.~\ref{Fig03}(h)--(k).

With increasing SOC, the minima of the lowest magnon branches shift away from the original Goldstone momenta, and their excitation energies subsequently decrease. The pronounced softening at finite reduced momenta for $\lambda/t=0.05$ [Fig.~\ref{Fig03}(f),(l)] suggests an instability toward incommensurate magnetic order. Some magnetoexcitonic branches remain identifiable as sharp excitations even in the vicinity of this instability, demonstrating their robustness against SOC and the concomitant lifting of magnetic compensation.

\subsection{Effect of an external magnetic field}
\label{subsec:Zeeman}

Finally, we investigate the evolution of the collective excitation spectra under a magnetic field applied perpendicular to the triangular-lattice plane. This is motivated in part by experiments on the triangular-lattice semiconductor GdGaI, where an out-of-plane magnetic field induces a continuous distortion of the noncoplanar four-sublattice spin configuration and enables the control of scalar spin chirality domains~\cite{Okuma2024arXiv,Okuma2026arXiv}. Although the formation of the magnetic order in GdGaI has been discussed in terms of exciton condensation involving itinerant electron-hole bands coupled to localized Gd $4f$ moments via Hund's coupling, the magnetoexcitons considered here arise as finite-energy collective excitations of an established itinerant magnetic order in the single-orbital Hubbard model.

To distinguish the effect of the magnetic field from that of SOC, we set $\lambda=0$ and introduce the Zeeman term
\begin{equation}
    \mathcal H_{\rm Z}=\frac{B_z}{2}\sum_{\mathsf r}
    \hat c^\dagger_{\mathsf r}\sigma^z\hat c_{\mathsf r},
    \label{eq:Zeeman}
\end{equation}
where $B_z$ is expressed in units of energy and the orbital coupling to the magnetic field is neglected. We perform SCHF calculations for both signs of $B_z$, starting from the same orientation of the tetrahedral spin configuration in Eq.~(\ref{eq:tetra}). This procedure enables us to investigate the response to opposite field polarities relative to a prepared magnetic texture, including configurations that need not correspond to the global energy minimum at finite magnetic fields. Such configurations are relevant to field-sweep protocols in which the initial magnetic texture is retained, subject to its local stability.

\begin{figure}[t]
    \centering
    \includegraphics[width=\columnwidth]{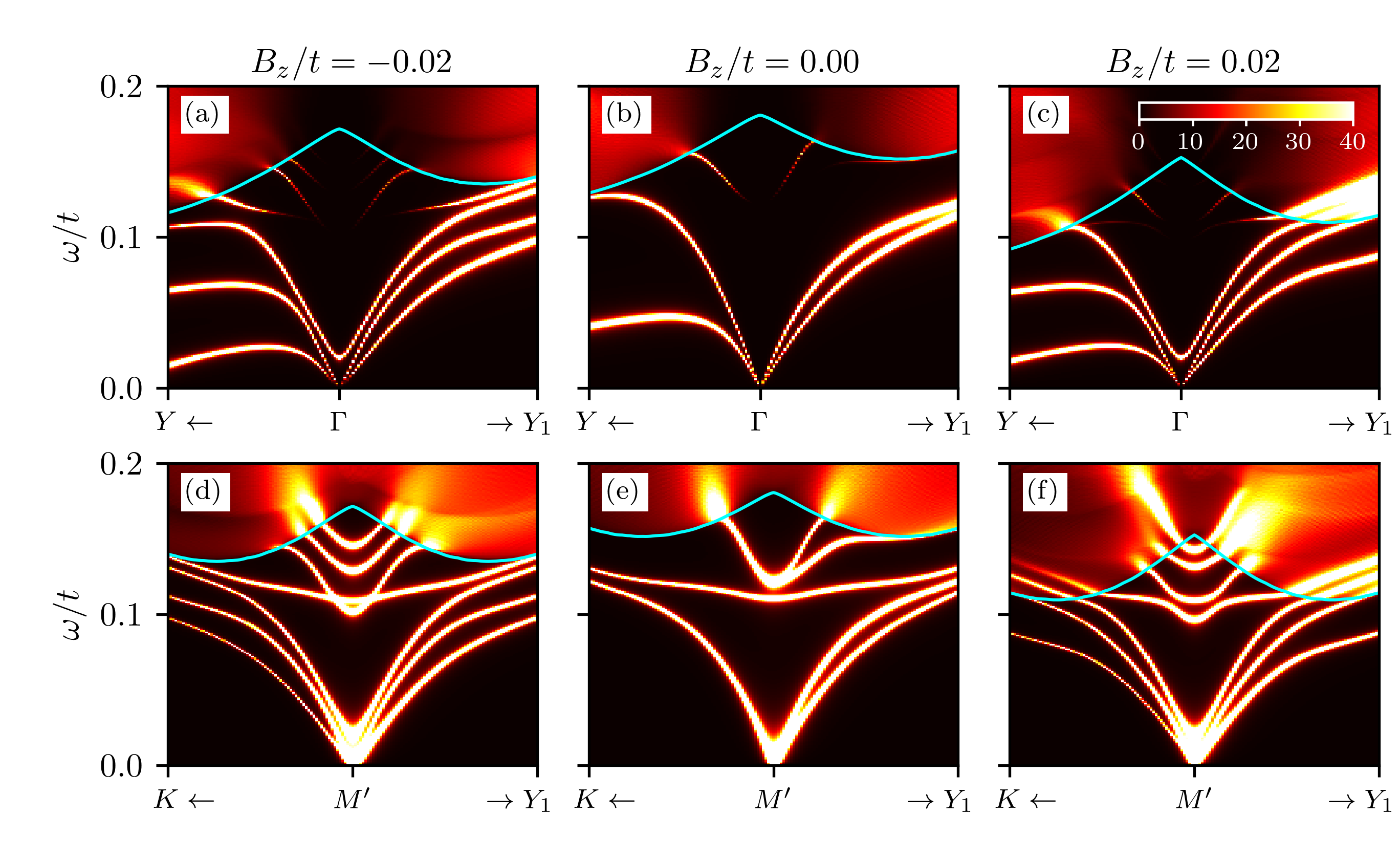}
    \caption{Laboratory-frame spin structure factor $S(\mathbf q,\omega)$ under an out-of-plane magnetic field in the absence of SOC at $n_e=3/4$ and $U/t=2.5$. The left, middle, and right columns correspond to $B_z/t=-0.02$, $0$, and $0.02$, respectively. The upper row [(a)--(c)] shows the excitation spectra in the vicinity of $\Gamma$ along the directions toward $Y$ and $Y_1$, whereas the lower row [(d)--(f)] shows those in the vicinity of $M'$ along the directions toward $K$ and $Y_1$. All panels use a common intensity scale.
    Cyan lines indicate the lower threshold of the particle-hole continuum.}
    \label{Fig04}
\end{figure}

Figure~\ref{Fig04} shows the dynamical spin structure factor at $B_z/t=0$ and $\pm0.02$. Unlike SOC, the Zeeman coupling reduces the global spin-rotation symmetry from $\mathrm{SU}(2)$ to $\mathrm{U}(1)$, corresponding to rotations about the magnetic-field axis. The field-distorted tetrahedral state spontaneously breaks this remaining continuous symmetry, ensuring the existence of one gapless Goldstone mode. Among the three magnon branches originating from the zero-field Goldstone modes, one develops a pronounced gap of $\omega=|B_z|$ at the center of the MBZ. This excitation corresponds to the Larmor precession of the total spin, whose frequency is fixed by the exact commutation relation $[\mathcal H_0+\mathcal H_{\rm Z},\hat S_{\rm tot}^{\pm}]=\pm B_z\hat S_{\rm tot}^{\pm}$, with $\hat S_{\rm tot}^{\pm}=\sum_{\mathsf r}\hat s_{\mathsf r}^{\pm}$. It thus constitutes a massive Goldstone mode~\cite{Watanabe2013PRL}. These commutation relations further imply that the positive-frequency laboratory-frame spin response at exactly $\Gamma$ is exhausted by the Larmor resonance, whereas the other collective modes at the same reduced momentum can carry finite spectral weight at $M'$.

The remaining two low-energy branches appear nearly gapless on the energy scale of Fig.~\ref{Fig04}, although only one is protected by the residual $\mathrm{U}(1)$ symmetry. The other is interpreted as a pseudo-Goldstone mode associated with the approximate orientational degeneracy of the tetrahedral spin configuration in a weak magnetic field. The tetrahedral symmetry of the zero-field state enforces an isotropic uniform magnetic susceptibility, leaving the orientational degeneracy intact to quadratic order in $B_z$. The leading symmetry-allowed orientational anisotropy is cubic in $B_z$, which, together with the field-induced uniform magnetization linear in $B_z$, generically yields a pseudo-Goldstone gap proportional to $B_z^2$ in the weak-field limit for the energetically favored orientation, as derived in Appendix~\ref{app:PseudoGoldstone}. The asymmetry of the SCHF magnetization upon field reversal at fixed magnetic orientation is consistent with the presence of the cubic term. The resulting hierarchy of gaps, $\Delta=0$, $\Delta\propto B_z^2$, and $\Delta=|B_z|$, contrasts with the SOC-induced gapping of all three Goldstone modes.

The magnetic field also completely lifts the threefold degeneracy of the magnetoexcitonic modes at the center of the MBZ. As seen at $M'$ in Fig.~\ref{Fig04}(d),(f), the triply degenerate excitation at zero field [Fig.~\ref{Fig04}(e)] splits into three nondegenerate modes for both signs of $B_z$. Some of the resulting branches extend into the energy range of the optical magnon, and their dispersions and spectral weights exhibit a pronounced dependence on the field polarity. The splitting pattern differs substantially from that induced by SOC in Fig.~\ref{Fig03}, reflecting the different ways in which the two perturbations break the symmetries of the tetrahedral magnetic state. Although the magnetoexcitons carry substantial local longitudinal spin and charge spectral weights, their longitudinal character with respect to the sublattice-dependent spin quantization axes does not imply insensitivity to a uniform magnetic field. The pronounced field-induced splitting thus provides an additional signature of the magnetic character of the itinerant magnetoexcitons.

Finally, we emphasize that the field-polarity dependence of the excitation spectra in Fig.~\ref{Fig04} does not imply a lifting of the degeneracy between opposite scalar spin chiralities by the Zeeman coupling alone. In the absence of SOC, the Hamiltonian at a fixed $B_z$ is invariant under the combined operation of time reversal and a global $\pi$ spin rotation about an axis perpendicular to the magnetic field. This operation reverses the scalar spin chirality while preserving the field-parallel magnetization. Furthermore, the global $\pi$ spin rotation alone maps the Hamiltonian at $B_z$ onto that at $-B_z$, ensuring identical spin-summed excitation spectra for the corresponding equilibrium states related by this rotation. The differences between the spectra at positive and negative $B_z$ in Fig.~\ref{Fig04} therefore originate from the inequivalent orientations of the magnetic field relative to the prepared tetrahedral spin configuration, rather than from an intrinsic asymmetry of the equilibrium response under field reversal. In contrast, the field-induced selection of scalar spin chirality domains observed in GdGaI~\cite{Okuma2024arXiv,Okuma2026arXiv} is consistent with the interplay between SOC and Zeeman coupling. SOC can couple the scalar spin chirality to an out-of-plane net magnetization, as discussed in the preceding subsection, thereby enabling the magnetic field to lift the degeneracy between opposite chiral domains.

\section{Discussion}

Our results highlight additional collective excitations carrying coupled local spin-amplitude and charge-density character beyond conventional transverse spin waves in itinerant noncoplanar magnets. These excitations reflect electronic degrees of freedom absent from the one-magnon sector of fixed-length spin Hamiltonians. Sublattice-dependent spin frames are particularly useful for identifying their character: a given Cartesian spin component can be longitudinal on one sublattice and transverse on another, whereas the local longitudinal projection directly probes changes in the ordered-moment amplitude at linear order. This approach provides a means of characterizing collective excitations in itinerant magnets with more general noncollinear or noncoplanar spin textures.

The microscopic nature of the magnetic degrees of freedom is important in assessing the extent of this spin-charge coupling. For example, the low-energy collective dynamics of skyrmion crystals in a Kondo-lattice model was found to display a separation between spin and charge excitation channels \cite{Eto2022}. In the Hubbard model, the moment amplitude itself is an electronic degree of freedom, so that a rigid-local-moment approximation is not imposed from the outset. The present results suggest a route to additional mixed-spin-charge excitations in the finite-energy, short-wavelength regime. This comparison does not imply a universal absence of spin-charge coupling in localized-moment magnets; effective charge or polarization operators associated with spin configurations may also give rise to electric activity.

The finite-momentum character of the response has implications for spectroscopy. The laboratory-frame spin spectral weight can contribute to the inelastic neutron-scattering response, whereas the charge-density weight provides a possible signature in momentum-resolved charge-sensitive probes. The local longitudinal structure factor is primarily a theoretical diagnostic: extracting it experimentally would require spin-polarization and sublattice information appropriate to the magnetic texture. Observation of a feature at a common energy and momentum in complementary probes would provide a way to investigate the mixed character of the excitations. Whether such a mode also contributes to uniform optical conductivity cannot be inferred directly from the finite-$\mathbf q$ density spectra, and requires a current~\cite{Hattori2024} or polarization response calculation.

The scalar-chiral electronic structure raises the question of whether the collective magnetoexcitonic bands can exhibit nontrivial topology~\cite{Eto2026OddParity} or contribute to transverse transport. Addressing these questions requires a characterization of the collective-mode eigenvectors and their separation from the electronic continuum, as well as an evaluation of the relevant transport responses. It would also be interesting to explore how SOC and Zeeman fields, particularly in their coexistence, modify the spin-charge character, stability, and possible topological properties of these modes. A systematic investigation of their interaction-strength dependence is another subject for future work.

\textit{Note added.}---During the preparation of this manuscript, we became aware of an independent study of dynamical spin-charge response in the same model~\cite{CostaFernandezRossier2026}, focusing on the charge redistribution induced by finite-wave-vector magnetic perturbations. Our work complements this study by identifying the local spin-amplitude character of collective excitations beyond conventional one-magnon modes and investigating the evolution of the excitation spectra under spin-orbit coupling and an external Zeeman field.

\acknowledgments
R.E. thanks Ryutaro Okuma for encouraging finite-field calculations.
This work was supported by JSPS KAKENHI (Grants No.~24H02231 and No.~25H00611) and JST CREST (Grant No.~JPMJCR20T1). M.M. was supported by Waseda University Grant for Special Research Projects (Grant No.~2025C-133). R.E. was supported by a Grant-in-Aid for JSPS Fellows (Grant No.~23KJ2047) and JSPS Overseas Postdoctoral Fellowship.

Codes and data are available from the corresponding author (R.E.) upon reasonable request. OpenAI's ChatGPT 6.2 Sol is used to help deriving a low-energy effective theory in a magnetic field presented in Appendix~\ref{app:PseudoGoldstone} and editing the manuscript.

\appendix
\section{Pseudo-Goldstone mode in a magnetic field}
\label{app:PseudoGoldstone}

Here, we derive the weak-field scaling of the pseudo-Goldstone gap discussed in Sec.~\ref{subsec:Zeeman} by considering the collective rotational dynamics of the tetrahedral spin configuration in the absence of SOC. We introduce a body-fixed spin coordinate system in which the four equilibrium moment directions at zero field are represented by
\begin{equation}
    \mathbf e_a\in\frac{1}{\sqrt{3}}
    \left\{
    (1,1,1),(1,-1,-1),(-1,1,-1),(-1,-1,1)
    \right\}.
    \label{eq:tetra_body_fixed}
\end{equation}
Let $\mathcal R\in\mathrm{SO}(3)$ denote the global rotation that transforms the body-fixed spin coordinate system into the laboratory frame. The direction of the laboratory-frame $z$ axis in the body-fixed coordinate system is then given by $\mathbf n=\mathcal R^{\mathsf T}\hat{\mathbf z}$, and the magnetic field is represented by $\mathbf b=B_z\mathbf n$ in this coordinate system.

The tetrahedral spin configuration is invariant under $\pi$ spin rotations about the three Cartesian axes combined with lattice translations that permute the magnetic sublattices. A cyclic permutation of the spin components combined with a threefold lattice rotation also leaves the magnetic configuration invariant. Accordingly, the free energy must be invariant under $(b_x,b_y,b_z)\rightarrow(b_x,-b_y,-b_z)$ and its cyclic counterparts, as well as under $(b_x,b_y,b_z)\rightarrow(b_y,b_z,b_x)$. These symmetry constraints forbid linear terms in the magnetic field, restrict the quadratic contribution to the isotropic invariant $b_x^2+b_y^2+b_z^2$, and allow $b_xb_yb_z$ as the only independent cubic invariant. After relaxing the field-induced internal distortions of the magnetic configuration at a fixed global orientation, the free energy per magnetic unit cell therefore admits the weak-field expansion
\begin{equation}
    F(B_z,\mathbf n)=F_0-\frac{\chi_0}{2}B_z^2
    +\kappa B_z^3n_xn_yn_z+\mathcal{O}(B_z^4),
    \label{eq:tetra_field_freeenergy}
\end{equation}
where $\chi_0$ is the zero-field uniform magnetic susceptibility per magnetic unit cell and $\kappa$ characterizes the leading nonlinear magnetic response. Note that the free energy at a fixed magnetic orientation need not be an even function of $B_z$, since time reversal $\mathcal T$ reverses both the magnetic field and the ordered moments. The absence of orientational anisotropy at quadratic order in $B_z$ is a consequence of the tetrahedral symmetry rather than an exact continuous symmetry of the finite-field Hamiltonian.

For nonzero $\kappa$, the leading orientational term in Eq.~(\ref{eq:tetra_field_freeenergy}) is minimized when $|n_x|=|n_y|=|n_z|=1/\sqrt{3}$, for which $|n_xn_yn_z|$ attains its maximum value of $1/(3\sqrt{3})$. These directions coincide with the four magnetic-moment directions $\mathbf e_a$ defined in Eq.~(\ref{eq:tetra_body_fixed}) and their opposites. The sign of $\kappa B_z^3$ determines whether $\mathbf n=\mathbf e_a$ or $\mathbf n=-\mathbf e_a$ is energetically favored. Thus, even in the absence of SOC, a weak magnetic field selects an orientation in which one of the four sublattice magnetic moments is parallel or antiparallel to the magnetic field, without lifting the degeneracy between opposite scalar spin chiralities.

We next consider small fluctuations about such a stationary configuration. Without loss of generality, we take $\mathbf n_0=p(1,1,1)/\sqrt{3}$, where $p=\pm1$ distinguishes the two opposite orientations of the field axis relative to the tetrahedral spin configuration. Let $\theta_x$ and $\theta_y$ denote infinitesimal rotation angles of the magnetic configuration about two mutually orthogonal axes perpendicular to the magnetic field, namely, the laboratory-frame $x$ and $y$ axes. Expanding the cubic invariant about $\mathbf n_0$ gives
\begin{equation}
    n_xn_yn_z=
    p\left(
    \frac{1}{3\sqrt{3}}
    -\frac{\theta_x^2+\theta_y^2}{\sqrt{3}}
    \right)+\mathcal{O}(\theta^3),
\end{equation}
where $\theta^2=\theta_x^2+\theta_y^2$. The corresponding change in the free energy is written as $\delta F=K_B(\theta_x^2+\theta_y^2)/2$, with the orientational stiffness
\begin{equation}
    K_B=-\frac{2p\kappa}{\sqrt{3}}B_z^3+\mathcal{O}(B_z^4).
    \label{eq:field_stiffness}
\end{equation}
For the energetically favored orientation, $p\kappa B_z^3<0$, and hence $K_B=2|\kappa||B_z|^3/\sqrt{3}+\mathcal{O}(B_z^4)$. The restoring force for rotations about axes perpendicular to the magnetic field thus emerges only at cubic order in the field.

To describe the dynamics of the magnetic configuration, we introduce its instantaneous angular velocity $\bm\Omega$ in the laboratory frame, defined by $(\dot{\mathcal R} \mathcal R^{\mathsf T})\mathbf v=\bm\Omega\times\mathbf v$ for an arbitrary vector $\mathbf v$. The total spin per magnetic unit cell, $\mathbf M=\sum_a\mathbf m_a/2$, generates global spin rotations and is therefore conjugate to the angular velocity. The energy cost of a small uniform magnetization at zero field is $\mathbf M^2/(2\chi_0)$, reflecting the isotropic uniform susceptibility of the tetrahedral state. Accordingly, the leading contribution to the uniform rotational Lagrangian is
\begin{equation}
    \mathcal L_2=
    \mathbf M\cdot\bm\Omega
    -\frac{\mathbf M^2}{2\chi_0}
    -B_zM_z,
    \label{eq:rotor_magnetization}
\end{equation}
where we have adopted the sign convention of the Zeeman term in Eq.~(\ref{eq:Zeeman}). Eliminating $\mathbf M$ through the stationary condition $\partial\mathcal L_2/\partial\mathbf M=0$ yields $\mathbf M=\chi_0(\bm\Omega-B_z\hat{\mathbf z})$ and
\begin{equation}
    \mathcal L_2=
    \frac{\chi_0}{2}
    |\bm\Omega-B_z\hat{\mathbf z}|^2.
    \label{eq:rotor_angularvelocity}
\end{equation}
Thus, the uniform magnetic susceptibility plays the role of the rotational inertia of the tetrahedral spin configuration.

The noncommutativity of spin rotations is essential to the dynamics at finite magnetic fields. Writing a small rotation about the equilibrium configuration as $\mathcal R=\exp([\bm\theta]_\times)\mathcal R_0$, where $[\bm\theta]_\times\mathbf v=\bm\theta\times\mathbf v$ and $\mathcal R_0$ denotes the equilibrium rotation matrix, the angular velocity is expanded as
\begin{equation}
    \bm\Omega=
    \dot{\bm\theta}
    +\frac12\bm\theta\times\dot{\bm\theta}
    +\mathcal{O}(\theta^2\dot\theta).
    \label{eq:angularvelocity_expansion}
\end{equation}
For the transverse rotational coordinates $\bm\theta=(\theta_x,\theta_y,0)$, the cross term $-\chi_0B_z\Omega_z$ in Eq.~(\ref{eq:rotor_angularvelocity}) consequently generates a contribution proportional to $\theta_x\dot\theta_y-\theta_y\dot\theta_x$. Including the leading orientational potential derived in Eq.~(\ref{eq:field_stiffness}), we obtain the effective Lagrangian
\begin{equation}
    \mathcal L_\perp=
    \frac{\chi_0}{2}(\dot\theta_x^2+\dot\theta_y^2)
    +\frac{M_z}{2}(\theta_x\dot\theta_y-\theta_y\dot\theta_x)
    -\frac{K_B}{2}(\theta_x^2+\theta_y^2),
    \label{eq:field_rotor}
\end{equation}
to leading order in the magnetic field and time derivatives, where $M_z=-\chi_0B_z+\mathcal{O}(B_z^2)$ is the equilibrium uniform spin magnetization per magnetic unit cell. The term linear in the time derivatives describes a Berry-phase-induced gyroscopic coupling between the two rotational coordinates~\cite{Petrova2011}. In the present system, its coefficient is determined, to leading order, by the field-induced uniform spin polarization.

The corresponding characteristic equation is
\begin{equation}
    (K_B-\chi_0\omega^2)^2-M_z^2\omega^2=0.
    \label{eq:field_characteristic}
\end{equation}
Since $K_B=\mathcal{O}(B_z^3)$ and $M_z=\mathcal{O}(B_z)$, the dimensionless ratio $\chi_0 K_B/M_z^2$ vanishes in the weak-field limit. For the low-frequency solution of Eq.~(\ref{eq:field_characteristic}), the inertial contribution $\chi_0\omega^2$ is therefore subleading compared with $K_B$, yielding the pseudo-Goldstone gap
\begin{equation}
    \Delta_{\rm pG}=\frac{K_B}{|M_z|}+\mathcal{O}(|B_z|^3)
    =\frac{2|\kappa|}{\sqrt{3}\chi_0}B_z^2+\mathcal{O}(|B_z|^3),
    \label{eq:pseudogoldstone_gap}
\end{equation}
for the energetically favored orientation. The quadratic field dependence thus results from the interplay between the leading symmetry-allowed cubic orientational anisotropy and the Berry-phase coupling linear in the magnetic field. Higher-order dynamical terms omitted from Eq.~(\ref{eq:field_rotor}) do not modify this leading scaling.

The higher-frequency solution corresponds, to leading order, to the Larmor mode with $\omega\simeq|M_z|/\chi_0\simeq|B_z|$, whose exact gap $|B_z|$ follows independently from the spin commutation relations~\cite{Watanabe2013PRL}. Together with the gapless mode associated with the spontaneous breaking of the residual $\mathrm{U}(1)$ spin-rotation symmetry about the field axis, the two modes discussed above account for the three low-energy magnon branches originating from the zero-field Goldstone modes. The quadratic scaling of the pseudo-Goldstone gap assumes a nonvanishing coefficient $\kappa$ of the cubic invariant in Eq.~(\ref{eq:tetra_field_freeenergy}); if this coefficient vanishes accidentally, the gap may arise at a higher order in the magnetic field.

\bibliography{bib}

\end{document}